\documentclass[12pt]{qst-arxiv}

\usepackage[utf8]{inputenc}
\usepackage[T1]{fontenc}
\usepackage{lmodern}
\usepackage{etoolbox} %
\usepackage[normalem]{ulem} %

\makeatletter
\renewcommand{\@makecaption}[2]{\vskip\abovecaptionskip
  \sbox\@tempboxa{\fontsize{10}{12}\selectfont {\bfseries #1.} #2}%
  \ifdim \wd\@tempboxa >\hsize
    \raggedright \fontsize{10}{12}\selectfont {\bfseries #1.} #2\par
  \else
    \global \@minipagefalse
    \hb@xt@\hsize{\hfil\box\@tempboxa\hfil}%
  \fi
  \vskip\belowcaptionskip}
\makeatother

\hypersetup{hidelinks,
  pdftitle={Reinforcement Learning for Online Entanglement Scheduling in Distributed Quantum Computing}}
\usepackage{amsmath,amssymb,amsfonts}
\usepackage{cleveref}

\usepackage{listings}
\usepackage{booktabs}
\usepackage{placeins}
\usepackage{needspace}

\usepackage[numbers,sort&compress]{natbib}

\renewcommand{\articletype}[1]{%
  \par\noindent{\Large\sffamily\vphantom{Ag}}\par
  \vspace{6mm}\noindent{\scriptsize\sffamily\bfseries\MakeUppercase{#1}}\par
  \vspace{2mm}}

\begin{document}
\articletype{Paper}

\title{Reinforcement Learning for Online Entanglement Scheduling in Distributed Quantum Computing}

\author{Luke Andreesen$^{1,*}$, Freya Shah$^2$,
Shobhit Gupta$^1$, Yutong Wang$^3$, Dyuman Bhattacharya$^1$,
Taylor L. Patti$^4$ and Manish Kumar Singh$^1$}

\affil{$^1$memQ, Inc., Chicago, Illinois, USA}

\affil{$^2$Department of Engineering Science,
University of Oxford, Oxford, United Kingdom}

\affil{$^3$Department of Computer Science,
Illinois Institute of Technology, Chicago, Illinois, USA}

\affil{$^4$NVIDIA, Santa Clara, California, USA}

\affil{$^*$Author to whom any correspondence should be addressed.}

\email{luke.andreesen@memq.tech}


\begin{abstract}

Distributed quantum computing offers a path to scaling up quantum computers
by connecting multiple processors. Remote gates between processors consume
Bell pairs generated stochastically over photonic links, and these pairs
decohere during storage. Compilation fixes which remote gates a program
requires, but not when their Bell pairs are generated. When several gates
compete for a link, the scheduler must decide at runtime which request to
serve next, a choice that shapes both execution time and fidelity. Here we
introduce an actor--critic reinforcement-learning scheduler that refines a
pretrained cost model with a transformer that accounts for interactions
among competing requests. The policy is fine-tuned with proximal policy
optimization and uses only information available at decision time. In
discrete-event simulations of eight 100-qubit circuits distributed across
two processors, it achieves the lowest mean execution time on seven,
outperforming rule-based and planning methods. The learned scheduler reduces
mean completion time relative to first-come, first-served dispatch on all
eight circuits, with the largest reduction of $15.6\%$ on an Ising-model
circuit. At a higher entanglement-generation rate, its advantage over a
critical-path priority heuristic persists on five of the eight circuits.
In a separate simulation of Ising circuits, a modeled $15\%$ reduction in
execution time raises fitted 28-qubit output-state fidelity by $47\%$,
although absolute fidelity remains low.
On an 18-qubit Ising circuit, the scheduler roughly halves mean Bell-pair
storage time. An illustrative distributed error-correction model projects
a lower logical failure probability as a result.
These results show that learned scheduling, which requires no changes to
hardware or compiled programs, can make better use of entanglement across
diverse distributed programs.
\end{abstract}

\section{Introduction}
\label{sec:introduction}
\begingroup
\begin{figure}[!htb]
  \centering
  \includegraphics[width=\linewidth]{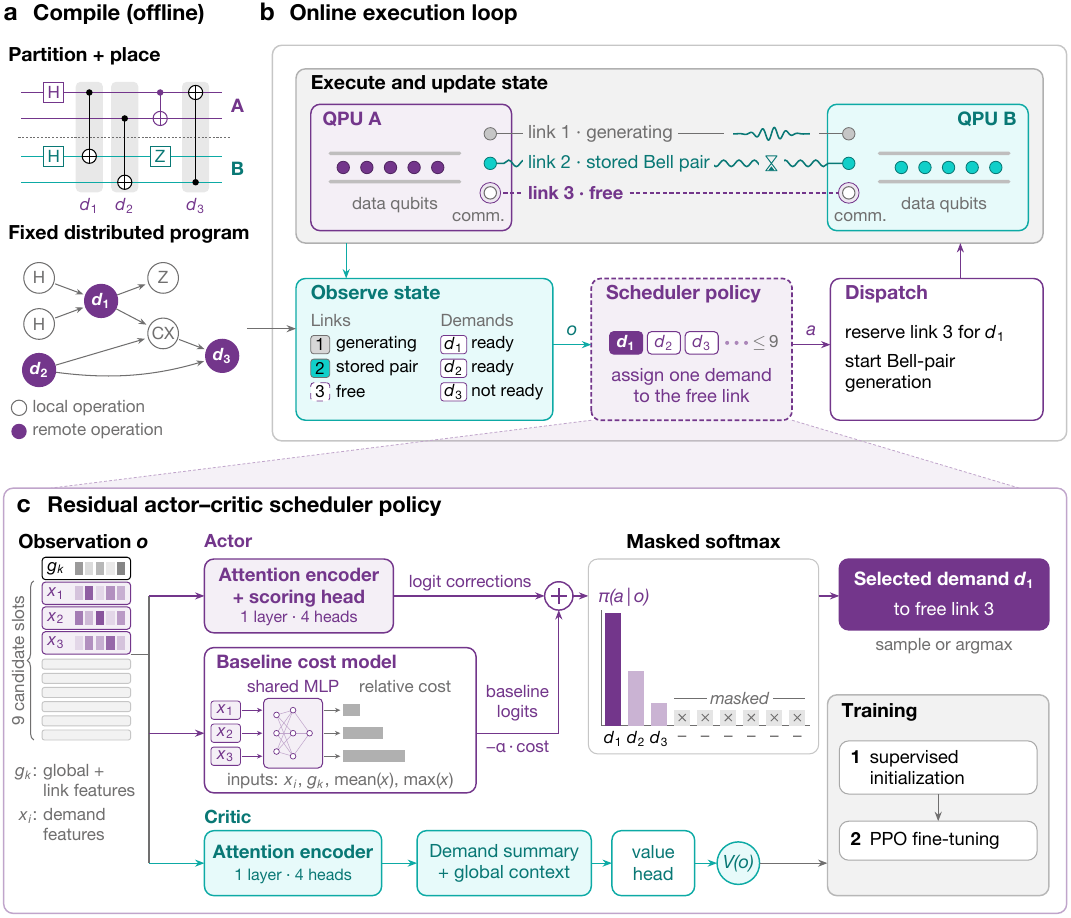}
  \caption{Online entanglement scheduling for distributed
  quantum circuits. (a)~Compilation fixes the distributed program and identifies
  remote operations requiring Bell pairs. The labels $d_i$ identify the corresponding demands. (b)~During execution, the scheduler
  observes circuit progress, link states, and pending demands, then assigns
  a feasible demand to a free link for Bell-pair generation. (c)~The actor adds logit corrections from the attention encoder and scoring head to the baseline logits from the baseline cost model. A masked softmax gives the action probabilities $\pi(a\mid o)$ given observation $o$. Each action $a$ selects a feasible demand for the free link. The critic's value head outputs $V(o)$, an estimate of the expected remaining return. Training begins with supervised initialization of the baseline cost model, followed by PPO fine-tuning. Section~\ref{sec:rl-policy} gives the architecture and training details.}
  \label{fig:headline-overview}
\end{figure}

Quantum computing offers new approaches to problems in
cryptography, materials science, and
chemistry~\cite{shor1997polynomial,lloyd1996universal,aspuruguzik2005molecular}.
Realizing these applications requires scaling quantum systems while
maintaining precise control, reliable operations, and sufficient
connectivity~\cite{ladd2010quantum,preskill2018nisq}. Distributed quantum
computing (DQC) addresses this challenge by connecting quantum processing
units (QPUs) that cooperate to execute a larger computation. Modular
architectures allow the system to grow through interconnected processors
while retaining manageably sized local
registers~\cite{cirac1999distributed,monroe2014modular}. Recent demonstrations
of distributed circuits across photonic links establish the feasibility of
this approach and motivate the development of software that uses intermodule
communication efficiently~\cite{main2025distributed,ainley2026qec}.

In entanglement-based DQC, remote operations consume Bell
pairs shared between processors. Photonic entanglement generation is
probabilistic: unsuccessful attempts are repeated until a detection event
heralds success~\cite{barrett2005efficient}. The compiled circuit specifies the required remote
operations, but their execution depends on entanglement becoming
available. As such, limited communication resources and storage decoherence make the
timing of preparation consequential. Generating a pair before its consuming
operation is ready can overlap communication with local computation, but
also occupies resources that another operation could use and allows the
pair's fidelity to degrade during storage. Moreover, prioritizing one
remote operation can unlock subsequent computation while delaying another.
Shorter circuit waits can also limit data-qubit dephasing
and improve output-state fidelity. 

Prior work on distributed quantum compilation and scheduling
has addressed several aspects of this coordination problem. Existing approaches partition
circuits, select communication protocols, and schedule local and remote
operations to reduce communication costs and execution
overhead~\cite{ferrari2021compiler,wu2022autocomm,cuomo2023optimized,
ferrari2023modular,sundaram2024distributed}.
Xu et al.\ schedule remote gates by choosing between gate and state
teleportation to minimize entanglement
consumption~\cite{xu2025remote,xu2026labubu}, while
Chandra et al.\ apply resource-constrained project scheduling to network
operations in partitioned
circuits~\cite{chandra2024network}. Yun et al.\ combine lookahead
with early scheduling within available entanglement
capacity~\cite{yun2026iris}. Kuo et al.\ train a reinforcement-learning
policy at compile time to choose communication operations that update qubit
placement~\cite{kuo2026architecture}.
At the network layer, I{\~n}esta et al.\ optimize entanglement
distribution policies in repeater chains whose memories impose storage
cutoffs~\cite{inesta2023optimal}, and Yu et al.\ propose a two-level framework
that couples network scheduling with hardware control~\cite{yu2025twolevel}.

Closest to our setting are approaches that adapt
execution to entanglement availability at runtime.
Promponas et al.\ use reinforcement learning under stochastic
entanglement generation to select qubit routing and entanglement generation
actions~\cite{promponas2024compiler}.
Pouryousef et al.\ study dynamic
remote-gate scheduling with pair-storage constraints while treating local
gate durations as negligible~\cite{pouryousef2025network}, and
Liu et al.\ coordinate execution with entanglement availability using dedicated pair
buffers~\cite{liu2025codesign}.
We isolate the runtime choice of which pending entanglement
demand to assign to an available link, holding the compiled program and
prescribed qubit placements fixed across policies. The model includes local
gate durations, link contention, and limited Bell-pair storage.

We introduce a reinforcement-learning scheduler for this
online problem and compare it with rule-based and planning methods under
matched stochastic outcomes. We evaluate eight 100-qubit benchmark circuits
distributed across two QPUs in discrete-event simulation. At a reference
entanglement-generation rate of 50~Hz, the learned scheduler reduces mean
simulated completion time by up to 15.6\% relative to first-come, first-served
dispatch, with benefits that depend on the workload and available resources.
The comparisons demonstrate
improvements from scheduling with the compiled program and hardware
unchanged. A separate study of 18-qubit circuits compares
the storage ages of consumed Bell pairs and uses an Ising circuit example to estimate
the effect of storage time on pair fidelity. We also simulate
reductions in makespan in a separate example to examine
how shorter execution affects output-state fidelity under dephasing.

Section~\ref{sec:hardware-model} describes the hardware model
and its assumptions, and Section~\ref{sec:scheduling-problem} formulates the
stochastic scheduling problem. Section~\ref{sec:algorithms} presents the
scheduling policies. Section~\ref{sec:results} reports and
interprets the results, and Section~\ref{sec:conclusion} summarizes the
findings and their implications. The appendices contain supporting studies
and formulations.

\endgroup

\section{Hardware model and assumptions}
\label{sec:hardware-model}
We consider two interconnected trapped-ion QPUs, each
containing \textit{data qubits} for computation and \textit{communication
qubits} for remote operations~\cite{main2025distributed}. We assume full
connectivity among the data qubits and between data and communication qubits
within each QPU. Each link comprises one communication qubit at each endpoint
and is treated as a single scheduling resource, available if and only if
both qubits are available. The reference
configuration connects the two QPUs by three links. The 18-qubit storage-age
study uses two links. The model specifies one- and two-qubit gate durations, the
measurement duration, the number of links, the per-link rate of successful
Bell-pair generation, and the Bell-pair storage cutoff. Local gate and
measurement durations come from a reported trapped-ion timing profile and
are listed in Section~\ref{sec:results}.

\begin{figure}[!htb]
  \centering
  \includegraphics[width=\linewidth]{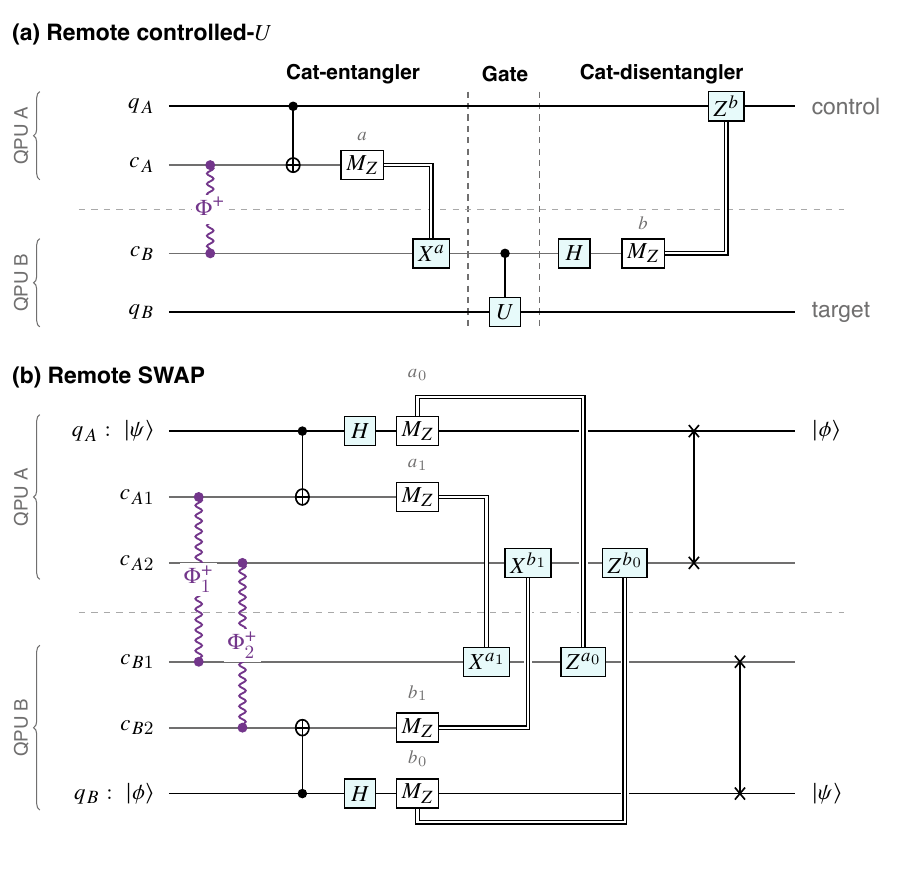}
  \caption{Remote controlled-$U$ and remote SWAP.
  (a) A Bell pair on $c_A,c_B$ lets $q_A$ control a local $U$ on $q_B$
  through the cat-entangler and cat-disentangler.
  (b) Two Bell pairs on $(c_{A1},c_{B1})$ and $(c_{A2},c_{B2})$ support
  reciprocal state teleportations. Measurements at both QPUs supply outcomes
  for conditional Pauli corrections, while local SWAPs then place the received
  states on the opposite data qubits.}
  \label{fig:remote-operations}
\end{figure}

A distributed quantum compiler maps each circuit to the target architecture~\cite{andreesen2026modular}. It partitions the circuit qubits across the QPUs and inserts remote operations to implement interactions between qubits assigned to different processors.
Gate teleportation uses a shared Bell pair to implement
controlled gates between qubits on different
QPUs~\cite{yimsiriwattana2004generalized,eisert2000optimal}. The compiler can
group compatible gates that share a control qubit and act on targets on the
same remote QPU into a \textit{gate packet}. The gates in a packet share one
Bell pair, reducing the entanglement required compared with implementing
each gate separately~\cite{yimsiriwattana2004generalized}.
Figure~\ref{fig:remote-operations}(a) shows a packet containing a single controlled-$U$, where
$U=X$ gives a remote CNOT.

\textit{State teleportation} transfers a qubit's state to the
other QPU using one Bell pair and two classical measurement outcomes for
Pauli corrections~\cite{bennett1993teleporting}. The compiler implements a
\textit{remote SWAP} through two reciprocal state
teleportations~\cite{yimsiriwattana2004generalized}, consuming two Bell pairs
on distinct links, as shown in Figure~\ref{fig:remote-operations}(b). By
preserving the number of occupied data qubits on each QPU, the exchange allows the compiler
to change placement even when all data qubits on both QPUs are occupied.

The photonic links use a heralded two-photon protocol to generate Bell pairs. One execution of the protocol is a generation attempt. The link makes successive attempts until a detector signal confirms success~\cite{main2025distributed}. The per-link generation rate, measured in hertz, is the mean number of heralded successes per second of active generation.
Each link can generate or hold only one Bell pair at a time.
A generated pair waits until its assigned remote operation is ready,
including the availability of any other required Bell pairs. We impose a
fixed storage cutoff $\tau$, measured from heralded generation. An unused
pair reaching this cutoff is discarded, releasing the link for regeneration.
We use $\tau=50$~ms at the reference setting to examine the tradeoff between
early generation and expiry before use. This cutoff is an illustrative
scheduling proxy rather than a measured physical lifetime.

\section{Stochastic scheduling problem}
\label{sec:scheduling-problem}
We formulate distributed-circuit execution and entanglement
generation as an extension of the stochastic resource-constrained project
scheduling problem (SRCPSP)~\cite{moehring2000linear}. The circuit's completion time is its
\textit{makespan}, which we seek to minimize in expectation. A feasible schedule
executes each compiled operation exactly once, after its predecessors complete
and its required resources become available. Operations sharing an exclusive
resource cannot overlap. An
entanglement-consuming operation can start only when all required Bell pairs
are simultaneously available and unexpired; each pair can be consumed only
once.

The scheduler receives the compiled operation directed
acyclic graph (DAG), illustrated schematically in
Figure~\ref{fig:headline-overview}(a). Nodes represent gates and measurements,
and edges encode data and classical-control dependencies. For a remote
controlled-gate packet, the compiler places the cat-entangler before the remote
gates and the cat-disentangler after them, as shown in panel (a) of
Figure~\ref{fig:remote-operations}. The compiled program fixes operation
durations, qubit requirements, and Bell-pair demands attached to consuming
operations. Bell-pair generation is stochastic and tracked through runtime
link state rather than as an ordinary node in the compiled DAG.

The discrete-event simulator tracks operation and link states
and starts ready operations when their resources are available. It processes
operation completion, Bell-pair generation and expiry, and resource release.
At each decision, the simulator presents one free link to the policy. The
policy must select a Bell-pair demand if one is compatible with the offered
link and current reservations. If none is compatible, the simulator leaves
the link idle and advances execution until the next decision. Selecting a
demand starts generation and reserves the link for its consuming operation.
The link remains reserved during generation and storage. Expiry releases the
link if the pair is unused. If the pair is consumed, the link is released
when the gate packet's cat-disentangler completes, or when the consuming
operation completes if there is no cat-disentangler.
Selecting a consumer before it is ready allows
generation to overlap with preceding computation, which we call
\textit{entanglement prefetching}.
Separate decisions at the same simulated time can assign
free links to different demands or reserve the two links required by a
single remote SWAP.

We model the waiting time for Bell-pair generation on each
link as exponentially distributed with rate $\lambda$, so the success
probability over an interval of duration $\delta$ is
\begin{equation}
  p=1-\exp(-\lambda\delta).
  \label{eq:entanglement-success-probability}
\end{equation}
{Here $\lambda$ is the rate of successful Bell-pair generation
per link.}
We use $\delta=1~\mu\mathrm{s}$ to sample generation durations as a geometric
number of independent intervals. This is the generation-time resolution of
the model, not a measured hardware retry interval.
\par

Decisions use the compiled circuit and observed execution
state, including circuit progress, operation readiness, link states,
Bell-pair availability, and existing reservations. These inputs support
estimates of consumer readiness, remaining critical-path work, and how long a
pair may wait before use. The policy has no access to future generation
outcomes.
\par

\section{Scheduling algorithms}
\label{sec:algorithms}
\subsection{Shared scheduling interface}

First-come, first-served (FCFS), Priority dispatch, RL, and
approximate dynamic programming (ADP) use the interface defined in
Section~\ref{sec:scheduling-problem}. For each Bell-pair
demand, the compiler specifies the permitted assignments of links to consuming operations. The simulator
offers free links in a fixed order. A demand is compatible with the offered
link if that link and any links already reserved for the demand can form part
of a permitted assignment. Each policy receives up to nine compatible demands expected to need Bell-pair generation now or within the next 10~ms, and the earliest-ready compatible demand is always included. Readiness estimates use
observed predecessor completions, scheduled ends of running operations, and remaining deterministic operation durations, without revealing unresolved entanglement-generation delays. 

The four policies above select a demand when the simulator offers a free
link. The fitted protocol also runs online, but its service order is set
before execution. We use the OR-Tools constraint programming with
satisfiability (CP-SAT) solver~\cite{perron2026cpsat} to fit link
assignments, per-link queues, and generation start rules across sampled
scenarios. During execution, each link serves its queue in order, and
observed events determine when generation starts.
\par

\subsection{First-come, first-served (FCFS)}
All entanglement demands are known after compilation, so their compiler
nominal start times define arrival order. Here, \emph{nominal}
refers to the compiler's deterministic operation schedule without waiting
for Bell-pair generation. FCFS selects the legal candidate
with the earliest nominal start time, breaking ties by consumer operation
identifier. This ordering applies within the candidate window, such that an
unavailable earlier demand does not prevent another legal candidate from
being served.

\subsection{Priority dispatch}
Priority dispatch scores downstream urgency against
anticipated occupation of a link by a stored pair. For candidate $i$, let
$c_i$ be the remaining downstream critical-path duration, $\hat t_i$ the
estimated consumer-ready time, $t$ the current time, and $\mathbb{E}[G]$ the
mean generation duration. The predicted holding time and priority are
\begin{equation}
 {H_i}=\max\{\hat t_i-(t+\mathbb{E}[G]),0\},
 \qquad s_i=c_i-{H_i}.
 \label{eq:priority-dispatch}
\end{equation}
The legal candidate with the largest $s_i$ receives the active link. Ties are
resolved by earlier estimated readiness, earlier nominal start time, and
smaller consumer operation identifier, in that order. Scoring
is linear in the bounded candidate count and requires neither training nor
simulation of future trajectories.

\par

\subsection{Reinforcement-learning policy}
\label{sec:rl-policy}

We train an actor--critic scheduler using proximal policy optimization
(PPO)~\cite{schulman2017proximal}. The actor,
\(\pi_\Theta(i\mid o)\), defines a probability distribution over feasible
demands, and the critic, \(V_\phi(o)\), estimates the expected remaining return.
At decision step \(k\), the policy receives an observation
\(o_k\) comprising a global context vector \(g_k\) and a feature vector
\(x_i\) for each candidate demand \(i\). The context describes circuit
progress and communication-link availability, while candidate features encode
readiness, remaining critical-path duration, predicted Bell-pair holding
time, outstanding pair requirements, and competing resource capacity. These
features use only the compiled circuit and observed execution history. The
action \(a_k=i\) selects a demand under the shared scheduling interface,
with infeasible demands excluded by a resource-constraint mask.

\subsubsection{Reward and policy optimization.}

The reward is the negative elapsed simulation time between consecutive
scheduling decisions, normalized by the compiled circuit's nominal makespan
\(T_{\mathrm{nom}}\). For an episode spanning \(t_0\) to \(t_K\),
\begin{equation}
  r_k=-\frac{t_{k+1}-t_k}{T_{\mathrm{nom}}},
  \qquad
  R=\sum_{k=0}^{K-1}r_k=-\frac{t_K-t_0}{T_{\mathrm{nom}}}.
\end{equation}
Maximizing the expected undiscounted return therefore minimizes expected
makespan for a fixed circuit. We train the actor using PPO's clipped
objective~\cite{schulman2017proximal} and compute its advantage estimates
using generalized advantage estimation (GAE)~\cite{schulman2016gae}.

\subsubsection{Actor and critic architectures.}

As illustrated in Figure~\ref{fig:headline-overview}(c), the actor combines a
pretrained candidate-cost estimator with an attention-based correction
network. A shared multilayer perceptron estimates the cost
\(\widehat c_\theta(o_k,i)\) from the candidate features \(x_i\), global
context \(g_k\), and elementwise mean and maximum features of the feasible
candidates. Before PPO training, this network is trained by supervised
learning: from each circuit state, we simulate each feasible demand as the
next choice and use Priority dispatch for all subsequent decisions.
Completion times under matched stochastic generation outcomes yield relative
cost targets, centered across candidates and normalized by the mean Bell-pair
generation time.

The attention branch embeds the context vector \(g_k\) and candidate features
\(x_i\) (Figure~\ref{fig:headline-overview}(c)) as learned tokens \(h_g\) and
\(h_i\), respectively, and processes them with a transformer
encoder~\cite{vaswani2017attention}. The critic forms analogous tokens with
separate parameters. The network applies the same scoring operations to every candidate and computes attention from candidate and context features, so each candidate keeps its score when the slots are reordered.

The attention branch produces a correction \(\Delta_\psi(o_k,i)\), which is combined with the pretrained cost estimate to form the actor logits,
\begin{equation}
    z_i=-\alpha\widehat c_\theta(o_k,i)
+\Delta_\psi(o_k,i),
\end{equation}
where \(\alpha>0\) is a learned scaling parameter. A masked softmax over
feasible demands defines \(\pi_\Theta(i\mid o_k)\). The correction output is
initialized to zero, preserving the pretrained cost-based policy at the start
of PPO training; both actor branches are subsequently optimized jointly.
Training samples actions from this distribution, whereas evaluation uses
only the actor and selects the highest-probability feasible demand.
Appendix~\ref{app:rl-hyperparameters} records the network dimensions and critic
implementation, and Table~\ref{tab:rl-hyperparameters}
lists the training hyperparameters for the main eight-circuit comparison.

\subsection{Approximate dynamic programming (ADP)}

ADP evaluates scheduling decisions using one-step Monte Carlo
rollout. We include it as a planning reference; its per-decision simulation
cost makes it impractical for real-time control.
Let $s$ denote the observed scheduling state
and $a$ a legal action selecting a pending entanglement demand for the active
free link. The planner samples $F$ conditional generation scenarios, where
$F$ is the number of scenarios and $f=1,\ldots,F$ indexes them. For each action
and scenario, it takes $a$ once and then follows Priority dispatch until circuit
completion. Let $C_f(s,a)$ denote the remaining makespan of this continuation.
The estimated remaining makespan, $\widehat Q(s,a)$, is the average over the
$F$ scenarios:
\begin{equation}
  \widehat Q(s,a)=\frac{1}{F}\sum_{f=1}^{F} C_f(s,a).
\end{equation}
Only the selected action is executed in the live simulator;
the planner resamples and replans at the next decision.
All candidate actions are evaluated on the same sampled
generation scenarios, and each simulated continuation starts from the observed
state under the same scheduling interface as the live run; the sampled
generation times do not use the live run's actual future outcomes.

In the reported results, ADP uses $F=16$ scenarios per
decision and follows Priority dispatch unless a one-sided paired $t$-test indicates
that another action has a lower mean remaining makespan. To account for
testing several alternatives at each decision, we divide the significance
threshold of $0.05$ by the number of alternatives tested. If several
alternatives pass, ADP chooses the one with the lowest mean remaining
makespan. If only a single legal action exists, no rollout is performed and that action is executed.

\begingroup

\subsection{Fitted CP-SAT protocol}
\label{sec:fitted-cpsat}

We fit each protocol offline by minimizing mean makespan across sampled sets of generation durations. The solver fixes a link assignment for each demand, an ordered queue for each link, and a generation start rule for each pair. Generation can start when the demand reaches the front of the queue and the assigned link is free. The start rule can also require that all predecessors of the consuming operation have finished. A \emph{tape} is a reproducible set of generation outcomes for a simulation run. On unseen tapes, each protocol follows these rules and determines start times from observed events. We select the protocol with the lowest mean makespan on separate validation tapes and evaluate it on held-out test tapes.
We used generative AI tools, specifically Anthropic's Claude and OpenAI's Codex,
to help formulate the CP-SAT scheduling model.
Appendix~\ref{app:cpsat-formulation} describes the model and fitting procedure.
\endgroup

\par

\section{Results}
\label{sec:results}

\subsection{Evaluation framework}

The policy evaluations use discrete-event simulation of compiled distributed
circuits as described in Section~\ref{sec:scheduling-problem}. All methods use the same compiled operations, dependencies, qubit partition,
and physical links. For an operation requiring two Bell pairs, the online
dispatch policies can use any of the three pairs of links. The fitted CP-SAT
protocol considers two of those three combinations, as described in
Appendix~\ref{app:cpsat-formulation}. The eight-instance comparisons use 100-qubit benchmark circuits,
each partitioned between two QPUs with 50 data qubits per QPU and compiled
using the same protocol.

RL, FCFS, and
Priority dispatch are evaluated on the same 200 test tapes per instance.
Generation outcomes are indexed by the episode
seed, entanglement demand, physical link, and generation-cycle number.
Matching physical events therefore receive the same random draw regardless
of the order in which a policy requests them, although policies can nevertheless
visit different events and generate different schedules.

We measure scheduling performance by mean simulated circuit makespan, from
the start of execution to completion of the final operation. For each reference policy, we subtract the RL mean makespan from the reference policy's mean makespan and report the difference as a percentage of that reference mean.
For circuit-specific RL, each circuit has its own three models: validation
selects the best model from each of three training repetitions. All three
are evaluated on these same 200 held-out inputs, and the
reported RL mean averages the resulting 600 makespans. The reference-policy
mean averages its 200 matched outcomes. Positive values indicate shorter
RL makespan. Unless otherwise stated, confidence intervals
(CIs) are pointwise 95\% intervals, without adjustment for multiple
comparisons. For these policy comparisons, the intervals summarize variation
across the three RL models and shared test tapes.
Appendix~\ref{app:rl-hyperparameters} details the training and
checkpoint-selection procedure.

\subsection{Performance across workloads}

We compare policies on eight 100-qubit benchmark instances under a common
hardware setting with three direct links between the QPUs,
each with one communication qubit at either endpoint and capacity for one
Bell pair. We obtained local operation durations from the Forte backend
characterization through the IonQ Quantum Cloud API~\cite{ionqBackendTiming}.
The durations were $130~\mu\mathrm{s}$ for a one-qubit gate,
$970~\mu\mathrm{s}$ for a two-qubit gate, and
$150~\mu\mathrm{s}$ for measurement. We combine this local timing profile
with the simulated photonic interconnect described in
Section~\ref{sec:hardware-model}, where each generating link has a successful
Bell-pair generation rate of 50~Hz.
This reference rate is consistent with the range of entanglement generation
rates reported for photonic links between trapped-ion
modules~\cite{main2025distributed,stephenson2020highrate}.
The suite spans Ising-ring evolution, parameterized entangling circuits
(RealAmplitudes, IQP, ZZ linear, and ZZ pairwise), W-state preparation,
a Simon query, and Cuccaro ripple-carry addition. These workloads provide
different interaction patterns and operation dependencies at the same
qubit count.

\begin{figure}[!htb]
  \centering
  \includegraphics[width=150mm]{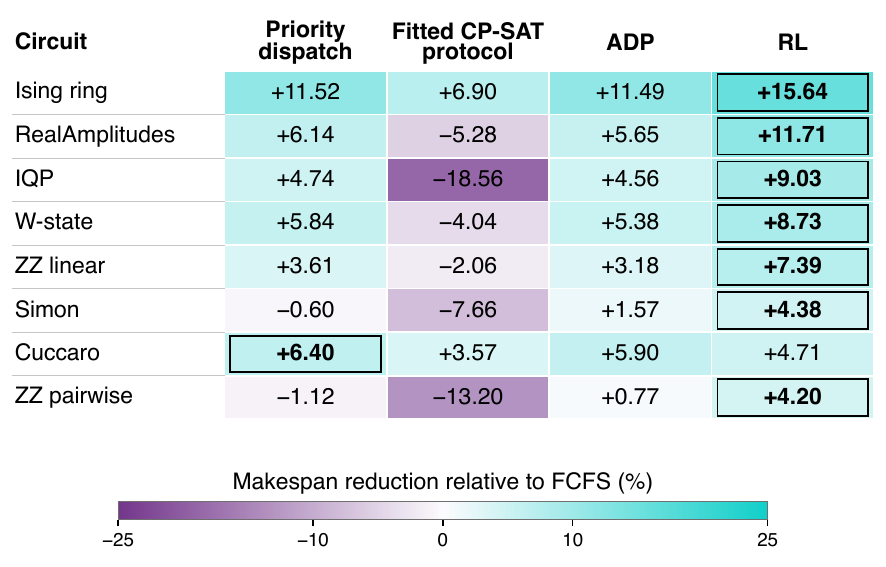}
  \caption{{Policy comparison on eight 100-qubit benchmark
  circuits at the two-QPU, three-link, 50~Hz reference setting with 50~ms
  Bell-pair expiry. Cells give reductions in mean simulated makespan relative to
  FCFS, where teal indicates a shorter makespan and purple
  indicates a longer makespan.
  Outlines mark the lowest displayed point mean. RL means average three RL models on 200
  shared test tapes. Simulated makespan excludes RL
  training, CP-SAT fitting, and ADP planning time.}}
  \label{fig:rl-50hz-methods}
\end{figure}

Figure~\ref{fig:rl-50hz-methods} shows that the choice of
entanglement scheduler can substantially shorten execution at a fixed hardware
setting. RL reduces mean makespan relative to FCFS on all eight circuits, by
4.2--15.6\%, with the largest gains on Ising (15.6\%) and RealAmplitudes
(11.7\%). It has the lowest displayed mean on seven of the eight instances.
RL also outperforms Priority dispatch, reducing mean makespan by a
further 3.1--5.9\% on seven circuits. Cuccaro is the
exception: RL is 1.8\% slower than Priority dispatch, so RL's advantage over Priority dispatch depends on the workload.

\begin{figure}[!htb]
  \centering
  \includegraphics[width=150mm]{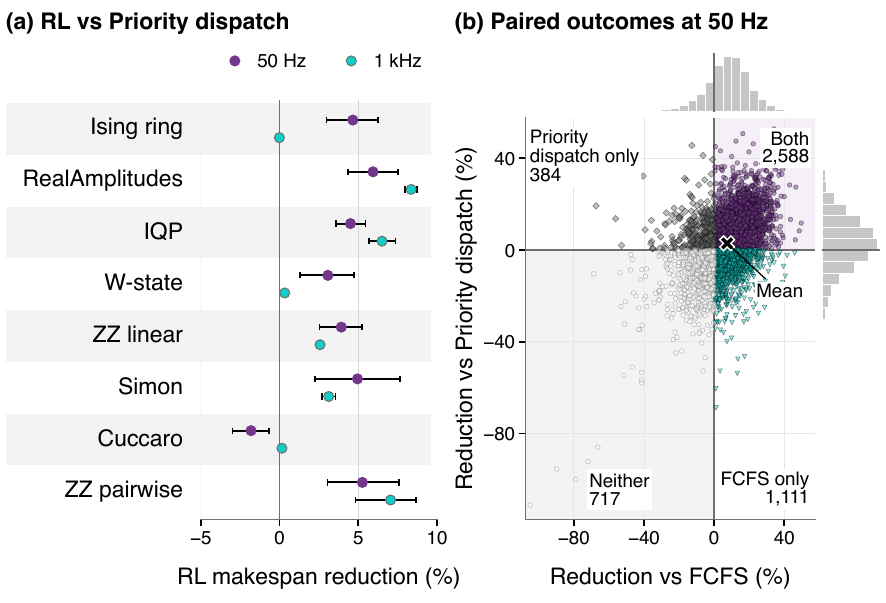}
  \caption{RL makespan reductions relative to the rule-based
  references on the same eight 100-qubit benchmark circuits with two QPUs,
  three links, and 50~ms Bell-pair expiry; positive values favor RL. (a)
  Reductions in mean simulated makespan relative to Priority dispatch at
  50~Hz (purple) and 1~kHz (teal) per link, with
  pointwise 95\% CIs. Each instance averages three RL models on
  200 paired test tapes. The intervals summarize variation across the RL
  models and matched test runs for the evaluated circuits.
  Figure~\ref{fig:rl-50hz-methods} gives the
  corresponding 50~Hz reductions relative to FCFS. (b) Paired outcomes at
  50~Hz. Each point compares one RL-model outcome with FCFS and
  Priority dispatch on the same tape. Quadrant labels count the outcomes in
  which RL beats both references, only one, or neither, and shapes
  distinguish these groups. Marginal histograms show outcome counts in
  five-percentage-point bins, and the cross marks the mean per-run
  percentage change across the eight circuits. Each circuit contributes three
  models on 200 shared tapes; counts describe these fixed instances.}
  \label{fig:rl-50hz-paired-gains}
\end{figure}

Figure~\ref{fig:rl-50hz-paired-gains} builds on the comparison of mean makespans in Figure~\ref{fig:rl-50hz-methods}. Panel~(a) tests whether RL’s advantage over Priority dispatch persists at a higher Bell-pair generation rate, and panel~(b) shows how often RL finishes ahead of the reference policies in individual runs. In panel~(a), positive values indicate a shorter RL mean makespan, and intervals above zero indicate gains that hold across RL models and test tapes. At 50~Hz, all seven positive gains have intervals above zero, while Cuccaro's lies below zero. At 1~kHz, policies trained for that rate still reduce mean makespan by 2.6--8.4\% on five circuits, but the difference becomes small on Ising, Cuccaro, and W-state.
The wider Ising link rate sweep in Appendix~\ref{app:ising-link-rate-sweep}
(Figure~\ref{fig:ising100-transformer-rate}) shows how mean makespan approaches
the circuit's completion time with no Bell-pair generation wait as the
per-link generation rate increases.
Shorter Bell-pair waits can reduce the influence of demand ordering on completion time.
RL's advantage is therefore most consistent at the lower rate. In panel~(b), each point compares one RL run with FCFS and Priority dispatch on the same 50~Hz test tape, so its quadrant shows which references RL outperformed. RL finishes ahead of both references in 53.9\% of runs, ahead of only FCFS in 23.1\%, and ahead of only Priority dispatch in 8.0\%. In the remaining 14.9\%, both references finish at least as quickly as RL. Although RL has the shorter mean makespan on most circuits, it does not guarantee a shorter makespan in every run.

\begin{samepage}
The RL policies evaluated in Figures~\ref{fig:rl-50hz-methods}
and~\ref{fig:rl-50hz-paired-gains} were trained separately for each circuit,
raising the question of whether one policy can retain those gains across
the benchmark suite. A shared RL policy trained across all eight benchmark
circuits reduced mean makespan relative to FCFS on held-out runs of each
circuit. Both approaches used the same total number of simulated
scheduling decisions during the reinforcement-learning stage of training.
The shared policy had a shorter mean makespan than the separately trained
policies on four circuits and a longer mean makespan on the other four.
The observed differences were within 1.3\% of the circuit-specific mean
makespan on every circuit, and all eight confidence intervals for the
paired differences included zero (Appendix~\ref{app:pooled-rl}).
\par
\end{samepage}

\subsection{Scheduling decisions and Bell-pair storage}

For the 100-qubit Ising circuit, RL reduces mean makespan by $15.6\%$ relative to
FCFS and by $4.7\%$ relative to Priority dispatch
(Figures~\ref{fig:rl-50hz-methods} and~\ref{fig:rl-50hz-paired-gains}(a)).
To explore how RL achieves the additional gain over Priority dispatch, we
compare their choices at selected execution states and test the resulting
circuit completion times over repeated simulations.

\begin{figure}[!htb]
  \centering
  \includegraphics[width=150mm]{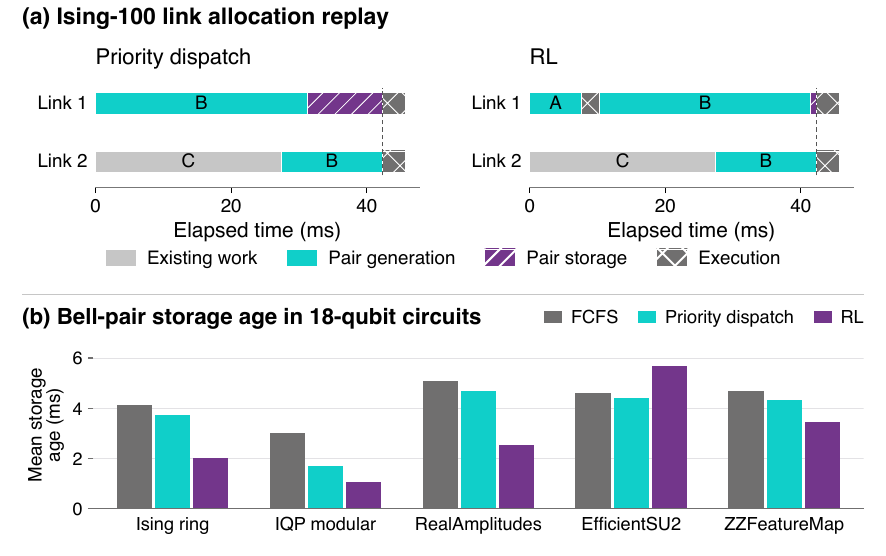}
  \caption{RL scheduling decisions and Bell-pair storage.
  (a)~Allocation of the one free link in an Ising-100 schedule. Operation A
  needs one Bell pair, B needs two, and C occupies the other two links.
  Both replays start from the same saved simulator state and use the same
  generation outcomes. The initial Link~1 assignment is B for Priority
  dispatch and A for RL. Both replays are then run to circuit completion
  using the same RL policy. Serving A first lets Link~1 serve A before
  starting generation of B's first pair. B begins execution at the same
  time in both replays, when its second pair is ready on Link~2. A finishes
  $23.1$~ms earlier, and B's Link~1 pair spends $0.8$~ms in storage instead
  of $11.1$~ms. In this matched replay, serving A first reduces the full
  circuit makespan from $629.1$ to $547.9$~ms, a reduction of $12.9\%$.
  (b)~Mean storage age of consumed Bell pairs for five separate 18-qubit
  circuits simulated with two QPUs, two links at 50~Hz per link, and a
  50~ms storage cutoff. Each bar gives equal weight to three run-level
  means, using the same three random seeds for all policies. The RL policy
  was trained separately for this study.}
  \label{fig:ising-local-allocation}
\end{figure}

Figure~\ref{fig:ising-local-allocation}(a) compares the demands
chosen by RL and Priority dispatch from the same Ising execution state.
Operations A and B are both ready, but A requires one Bell pair and B
requires two. With two links already committed to C, only Link~1 is free.
Priority dispatch uses it to generate B's first pair. That pair must then
wait in storage while another link generates B's second pair, a process
that can begin only after C releases the link. RL instead uses Link~1 to
generate A's pair and execute A before starting generation for B. B's first
pair is therefore ready later under RL, but still arrives before its second
pair, so B starts at the same time in both schedules. RL fits A into the
available time on Link~1, completing it $23.1$~ms earlier and reducing
storage of B's first pair from $11.1$ to $0.8$~ms without delaying B.

We select this example from one Ising run in which RL has a
lower makespan than Priority dispatch. To test this particular decision, we
start two replays from the same saved simulator state: one assigns the free
link to A, as RL chooses, and the other assigns it to B, as Priority dispatch
chooses. Both replays then use RL for all subsequent decisions and the same
generation outcomes. The total circuit makespan is $547.9$~ms when A is chosen
first and $629.1$~ms when B is chosen first, a reduction of $81.2$~ms
($12.9\%$). This comparison illustrates a useful decision, but does not
establish that the same choice reduces expected makespan across different
realizations of entanglement generation.

In a second example from the same Ising run, RL generates the missing Bell
pair for an operation that already holds one of the two it needs. From this
selected state, supplying the missing pair reduces mean makespan in paired
replays under either continuation policy.
The local-allocation example (Figure~\ref{fig:ising-local-allocation}(a)) and the pair-completion example
illustrate how consumer readiness, Bell-pair requirements, and
occupation of shared links can change the value of a scheduling choice
alongside downstream criticality. Such interactions favor evaluating a choice through
its consequences for the remaining program.

In a separate simulation study of five 18-qubit circuits, we measured
storage age from Bell-pair generation to consumption. RL reduced mean
storage age relative to FCFS on four of the five circuits, as shown in
Figure~\ref{fig:ising-local-allocation}(b). While the reward function does not directly optimize for storage age, the results suggest that the RL policy's focus on minimizing makespan can also lead to better storage characteristics. These simulated storage ages
provide inputs to the illustrative memory-noise analysis below.

\FloatBarrier

\subsection{Output-state and Bell-pair fidelity}

\begin{figure}[!htb]
    \centering
    \includegraphics[width=150mm]{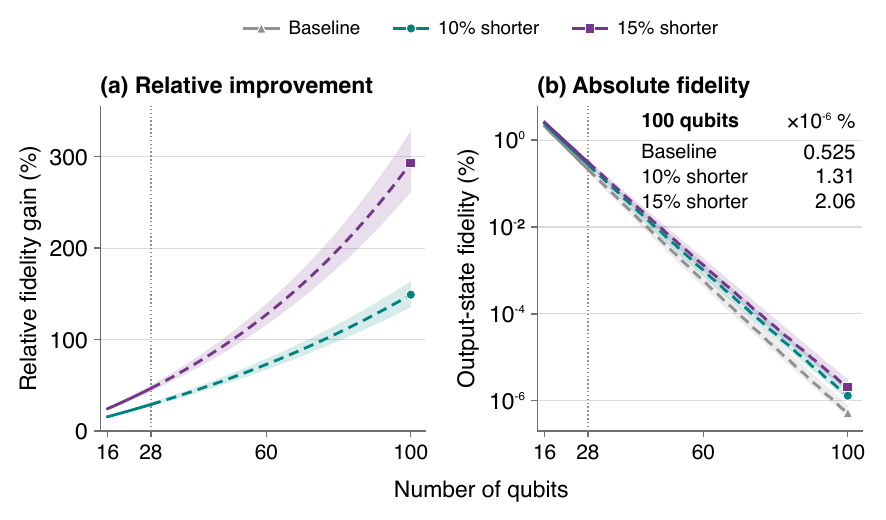}

    \caption{Illustrative fidelity projections from monolithic statevector
    simulations of depth-200 Ising circuits. (a)~Relative improvement over
    baseline and (b)~absolute output-state fidelity on a logarithmic percent
    scale. We shorten a 365.9~ms baseline by 10\% or 15\% by reducing waits
    between gate layers. In this dephasing-only model, data-qubit $T_2=1$~s
    controls how coherence decays over time. We use communication-qubit
    $T_2=50$~ms to set a fixed phase-error probability on cross-partition
    CNOTs. Solid lines show fits to simulations
    at 16--28 qubits. Dashed lines show illustrative extrapolations beyond
    that range. Shading shows approximate 95\%
    paired-bootstrap sampling bands and excludes model uncertainty.}
    \label{fig:ising-fidelity-projection}
\end{figure}

\Needspace{2\baselineskip}
To study how a shorter makespan could affect output-state fidelity, we
developed an illustrative dephasing model for a separate family of depth-200
Ising circuits. We evolve all data qubits in one statevector and model
communication noise with a fixed phase-flip probability on CNOTs that cross
the two-QPU partition. We shorten uniform waits between gate layers to
reduce makespan by 10\% or 15\%, holding gate durations and remote-gate
noise fixed. This isolates the effect of shorter waits on data-qubit
dephasing. We examine Bell-pair aging separately using the simulated storage ages in Figure~\ref{fig:ising-local-allocation}(b).

At 28~qubits, the upper end of the simulated range, the
fitted output-state fidelity rises from $0.214\%$ to $0.314\%$ for a 15\%
reduction in duration, a relative gain of 47\%.
A fit to simulations at 16--28 qubits projects relative
fidelity gains of 149\% and 293\% at 100 qubits for the 10\% and 15\%
makespan reductions, respectively (Figure~\ref{fig:ising-fidelity-projection}).
The corresponding absolute fidelities are only $1.31\times10^{-6}\%$ and
$2.06\times10^{-6}\%$, compared with $5.25\times10^{-7}\%$ for the baseline.
While this result indicates the potential value of makespan reduction in improving output-state fidelity, the absolute fidelity is far below the threshold for useful computation.

\FloatBarrier

We also use the storage-age results to estimate how pair
aging could play a role in the performance of fault-tolerant DQC schemes. This sensitivity calculation
varies the mean Bell-pair storage age and holds the other model inputs fixed.
For the 18-qubit Ising circuit in
Figure~\ref{fig:ising-local-allocation}(b), RL roughly halves the mean storage age
of consumed Bell pairs, from $4.1$~ms under FCFS to $2.0$~ms. Under an
illustrative memory-noise model, the Bell-pair infidelity at these mean
ages also falls by about half. We then use the surface-code model of Ramette et al.,
in which the interface between modules, or \emph{seam}, has its own error
threshold~\cite{ramette2024noisylinks}. If we take the Bell-pair infidelity
as the seam error rate and hold all other noise fixed, halving the
infidelity lowers the projected logical failure probability roughly
tenfold, from about $43\%$ to $4\%$ for a distance-7 code. Logical errors
respond this strongly because the model suppresses them as a high power of
the seam error rate.

\section{Conclusion}
\label{sec:conclusion}
We formulated online entanglement scheduling for distributed quantum circuits
with stochastic Bell-pair generation, limited communication resources, and
finite Bell-pair storage. Holding the compiled circuits fixed, reinforcement
learning (RL) reduced mean simulated execution time by 4.2--15.6\% relative
to first-come, first-served (FCFS) dispatch across eight 100-qubit benchmarks
and outperformed Priority dispatch on seven circuits at a per-link generation rate of 50~Hz.
RL retained an advantage over
Priority on five circuits at a twentyfold higher generation rate, and a
single policy trained across all eight circuits improved on FCFS on each one.
In a separate 28-qubit Ising dephasing study, shortening execution by 15\%
increased fitted output-state fidelity by 47\% relative to baseline. On an
18-qubit Ising circuit, RL cut the mean storage time of consumed Bell pairs
from 4.1 to 2.0~ms, corresponding to approximately half the storage-induced
infidelity in an illustrative memory-noise model.

Networking quantum processors offers a path to running circuits that exceed the
qubit capacity of any single module, but it makes intermodule entanglement a
key bottleneck. Bell pairs take far longer to generate than local gates take
to execute, arrive at unpredictable times, and lose fidelity while they
wait. Our results establish that the allocation of inter-QPU entanglement is a key factor
in the execution time of distributed quantum circuits.
By deciding which requests to serve as links become available, a learned
scheduler shortens execution on every benchmark circuit relative to FCFS and
outperforms both hand-designed rules and planners that simulate future
outcomes on seven of the eight. The storage results indicate that the same
decisions can also reduce fidelity loss by generating Bell pairs closer to
when they are consumed, so a single scheduler can potentially improve speed and fidelity
together. Because these gains come entirely from software, they require no
new hardware or recompilation and complement
advances in link rates, memory coherence, and compilation, making learned
scheduling a practical way to extract more performance from distributed
quantum hardware.

In preliminary simulations not reported here, RL also reduced mean execution time
relative to the rule-based policies when we used neutral-atom gate and readout
durations. Future work should benchmark the scheduler on neutral-atom,
superconducting, and other modalities and validate its gains on networked
hardware as it becomes available. Real-time deployment
could build on the two-level control framework of Yu et al.~\cite{yu2025twolevel},
the trapped-ion control software of Cheah et al.~\cite{quantnetrealtime}, and
the quantum-network operating system of Delle Donne et al.~\cite{delledonne2025qnodeos}.
We would target scheduling decisions that take less than one millisecond.
Extending the scheduler to fault-tolerant circuits
will require explicit modeling of the Bell pairs consumed by intermodule
syndrome extraction, classical communication latency, and decoder latency.
Because our fidelity estimates and logical-error projections used simplified
models, more detailed noise simulations should test whether rewarding
fidelity directly, or using a proxy such as Bell-pair age, can reduce
logical errors while preserving the execution-time gains.

\ack{
YW acknowledges support from NSF CISE CRII 2451714 and NSF CCF 2551504.

\vspace{\baselineskip}
\noindent\textbf{AI disclosure.} The authors used Anthropic Claude and OpenAI
Codex to assist with formulating the CP-SAT scheduling model, developing the
ADP rollout policy, writing scripts for training and evaluation, preparing
figures from the study results, and revising the manuscript text. The authors
reviewed the AI-assisted work and take full responsibility for the manuscript.}

\data{The data supporting the findings of this study will be made publicly available upon publication of this article.}

\clearpage
\appendix
\makeatletter
\let\mainseccntformat\@seccntformat
\renewcommand{\@seccntformat}[1]{%
  \ifstrequal{#1}{section}{Appendix~\thesection\quad}{\mainseccntformat{#1}}%
}
\makeatother
\setcounter{figure}{0}
\renewcommand{\thefigure}{A\arabic{figure}}
\renewcommand{\theHfigure}{A.\arabic{figure}}
\section{Ising link-rate sweep}
\label{app:ising-link-rate-sweep}

\begin{figure}[!htb]
  \centering
  {
  \setlength{\unitlength}{1mm}%
  \sffamily\fontsize{9bp}{11bp}\selectfont\color[HTML]{706F6F}%
  \begin{picture}(150,114)
    \put(0,0){\includegraphics[width=150mm]{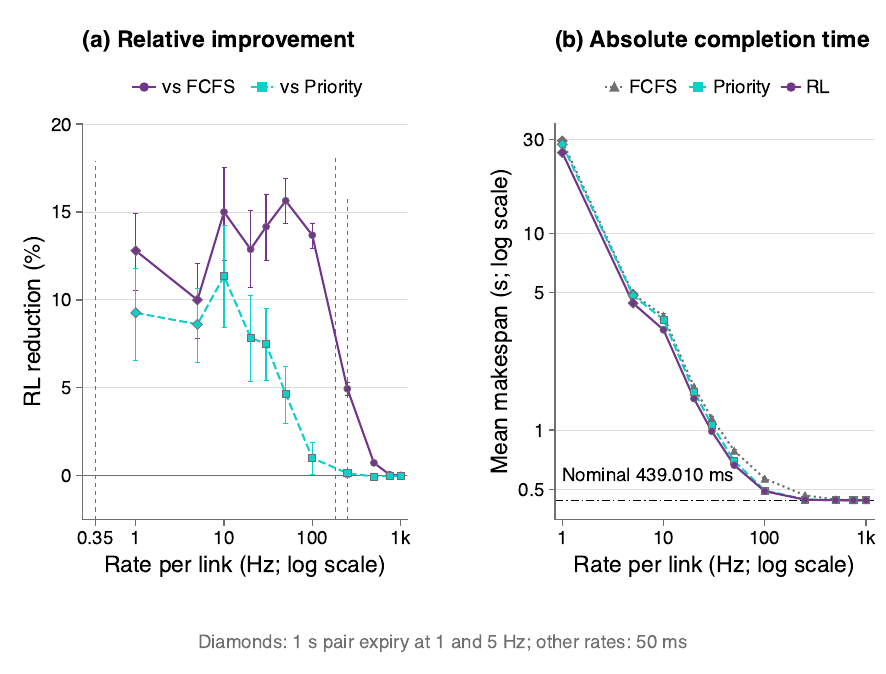}}
    \put(16.18,91.51){\makebox(0,0)[t]{\cite{saha2025timebin}}}
    \put(56.76,91.51){\makebox(0,0)[t]{\cite{stephenson2020highrate}}}
    \put(60.23,85.56){\makebox(0,0)[t]{\cite{oreilly2024fast}}}
  \end{picture}%
  }

  \makeatletter
  \renewcommand{\fnum@figure}{\figurename~\thefigure}
  \makeatother
  \caption{(a) RL reductions in mean
  makespan relative to FCFS and Priority dispatch across generation rates
  on a logarithmic rate axis
  for Ising-100 with two QPUs and three links. Each point averages three
  RL models on 200 paired tapes. Whiskers in both
  panels show pointwise 95\% CIs. Diamonds at 1 and 5~Hz use 1~s pair expiry. Other
  points use 50~ms. Dashed lines show experimental entanglement rates for
  context. Saha et al.~\cite{saha2025timebin} measured 0.35~Hz for remote
  time-bin entanglement with a $\pm10$~ns photon detection window.
  Stephenson et al.~\cite{stephenson2020highrate} reported 182~Hz for
  heralded remote Bell pairs. O'Reilly et al.~\cite{oreilly2024fast} reported
  $250\pm8$~Hz between two cotrapped ions under continuous sympathetic cooling.
  (b) Absolute mean makespan for RL, FCFS, and Priority
  dispatch at the same settings on logarithmic rate and makespan axes.
  The horizontal line marks the $439.0$~ms nominal makespan
  (no Bell-pair generation wait), a lower bound for this circuit.}
  \label{fig:ising100-transformer-rate}
\end{figure}

\FloatBarrier
\setcounter{figure}{0}
\renewcommand{\thefigure}{B\arabic{figure}}
\renewcommand{\theHfigure}{B.\arabic{figure}}
\section{Shared and circuit-specific RL policies}
\label{app:pooled-rl}

\begin{figure}[!htb]
  \centering
  \includegraphics[width=150mm]{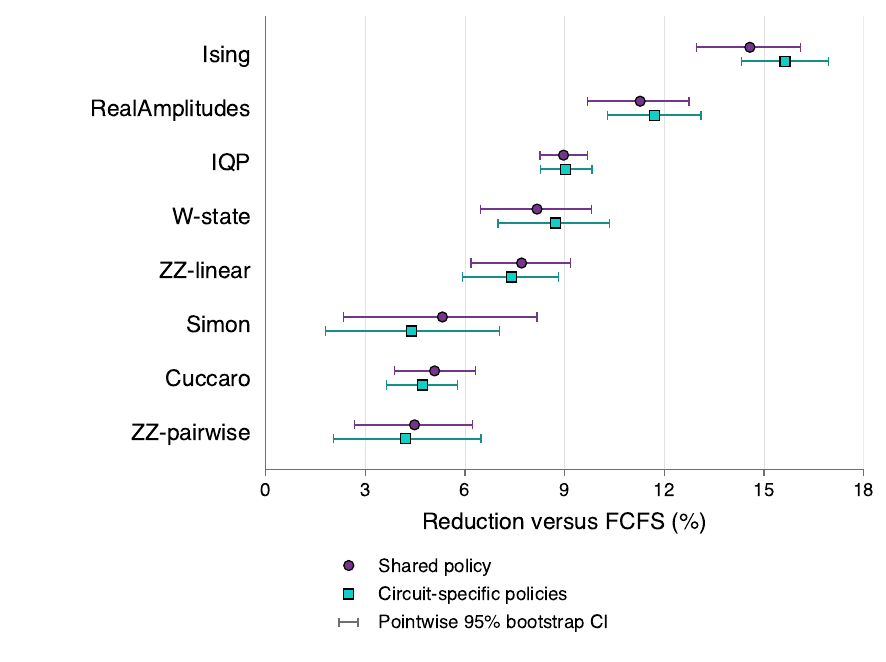}
  
  \makeatletter
  \renewcommand{\fnum@figure}{\figurename~\thefigure}
  \makeatother
  \caption{Shared (generalist) and circuit-specific (specialist) RL models
  relative to FCFS on the eight 100-qubit benchmark circuits. Points show
  reductions in mean simulated makespan; each series averages three RL
  models on the same 200 held-out test tapes per circuit. Whiskers show
  pointwise 95\% CIs. Reference setting: two QPUs, three links at 50~Hz per
  link, and a 50~ms storage cutoff.}
  \label{fig:generalist-specialists-fcfs}
\end{figure}

Figure~\ref{fig:generalist-specialists-fcfs} compares the shared generalist
policy with the circuit-specific specialists on the eight 100-qubit benchmark
circuits. Validation across all eight circuits selects one generalist model
per training repetition, three in all, and each is applied unchanged to every
circuit; the specialists comprise 24 models, three per circuit. Both regimes
use the same total PPO budget of 5,898,240 decisions, but the generalist is
trained on episodes from all eight circuits, so its initialization and
training objective differ from the specialists'. For each circuit, the three
generalist and three specialist models are evaluated on the same 200 held-out
test tapes, giving 600 paired outcomes per regime. Per-circuit intervals come
from a paired bootstrap with 5,000 replicates that resamples models within
each regime and test tapes jointly across regimes.

Both regimes reduce mean makespan relative to FCFS on all eight circuits,
with all 16 CIs above zero; the generalist's gains range from 4.48\% on
ZZ-pairwise to 14.57\% on Ising. Direct paired comparisons favor the
generalist on some circuits and the specialists on others, but all eight
intervals include zero, so the data resolve no difference in either direction
without establishing equivalence. Averaging the eight per-circuit reductions
with equal weight, the generalist reduces mean makespan by 8.19\% relative to
FCFS (CI 7.45--8.89\%) and by 3.76\% relative to Priority dispatch
(CI 2.98--4.47\%). The aggregate bootstrap resamples each generalist model
once across all circuits and then matched tapes within each circuit, so the
reuse of each model across circuits is preserved. These intervals are
conditional on the selected models and the fixed circuits.

\par

\FloatBarrier
\section{Fitted CP-SAT protocol}
\label{app:cpsat-formulation}
\begingroup
\color{black}

\subsection{Scheduling constraints}

For each compiled operation $o$, let $P(o)$ be its immediate predecessors,
$p_o$ its duration, and $S_o$ and $E_o=S_o+p_o$ its start and end times.
All times are integer microseconds. Demand $d$ requires $m_d$ Bell pairs
for consuming operation $c_d$. The solver selects one compiler-approved
assignment of distinct links to those pairs. The model restricts the
assignments so that each physical link occupies the same pair position
across all retained options for a demand. This excludes one of the three
link combinations available to the online policies for a two-pair demand
on three links. Sampled generation durations are fixed by demand and pair
position.

The link for pair $i$ of demand $d$ is reserved from the start of generation
$g_{d,i}$ through the end of the gate packet's cat-disentangler, or through
the end of $c_d$ if there is no cat-disentangler. The model assumes that
each link has dedicated communication qubits and that every operation on
those qubits belongs to a gate packet.
Link reservations enforce exclusive use of these qubits, and the compiled
dependencies fix the order of operations that share a data qubit.

The fitting model generates each pair once, with duration $t_{d,i}$.
To ensure that the pair is available and unexpired when consumed, the
consumption time must satisfy
\begin{equation}
  g_{d,i}+t_{d,i}\le S_{c_d}<g_{d,i}+t_{d,i}+\tau,
  \label{eq:cpsat-freshness}
\end{equation}
where $\tau$ is the storage cutoff measured from generation completion.

\subsection{Fitting and evaluation}

A fitting scenario $n$ is one sampled set of first-attempt generation
durations $t_{d,i}^{n}$. All scenarios share the same link assignments, link
queues, and generation start rules. A CP-SAT circuit constraint orders
the demands assigned to each link. The compiled dependencies, the queues,
and the start rules together define an acyclic graph of generation and
operation events. The model enforces acyclicity by assigning integer ranks
that increase along every dependency, including those involving
zero-duration operations.

In scenario $n$, let $U_{d,i}^{n}$ be the release time of the previous
demand on the assigned link, or zero for the first demand. When $c_d$ has
predecessors and the start rule requires waiting for them, $V_{d,i}^{n}$
is their latest completion time. In all other cases, $V_{d,i}^{n}=0$.
Let $\mathcal{B}_o^n$ contain the completion times $g_{d,i}^n+t_{d,i}^n$
of all pairs consumed by $o$, and let it be empty for other operations.
The start times satisfy
\begin{align}
  g_{d,i}^{n} &= \max\{U_{d,i}^{n},V_{d,i}^{n}\}, \\
  S_o^n &= \max\bigl(\{0\}\cup\{E_u^n:u\in P(o)\}
    \cup\mathcal{B}_o^n\bigr).
  \label{eq:cpsat-operation-event}
\end{align}
These equalities start generation and operations as soon as their
prerequisites are met and prevent the solver from inserting waits based on
future outcomes. The fit minimizes the sample mean makespan
$N^{-1}\sum_{n=1}^N\max_o E_o^n$ subject to
equation~(\ref{eq:cpsat-freshness}) in each scenario, using the relaxed
cutoff $\tau=10$~s because the fitting model has no regeneration.

We run four fits per circuit, each with $N=16$ scenarios and a 600~s solver budget.
Across the eight circuits, all 32 fits returned \texttt{FEASIBLE}, so the
solver found a protocol in every fit without certifying optimality.
The executable protocol contains only the selected link assignments,
queues, and generation start rules. An independent event evaluator checks
that these choices reproduce the fitted start times, and a schedule verifier
checks dependencies and resource use. The lowest mean makespan on 64
validation tapes selects the protocol evaluated on 200 held-out tapes.
Both validation and test runs use a 50~ms cutoff and regenerate expired
pairs. The queues retain their order during regeneration.

\endgroup

\section{RL model hyperparameters}
\label{app:rl-hyperparameters}
\setcounter{table}{0}
\renewcommand{\thetable}{\thesection\arabic{table}}
\renewcommand{\theHtable}{\thesection.\arabic{table}}
\subsection{Network architecture}

Each candidate demand is described by a 28-dimensional feature vector. The
candidate-cost multilayer perceptron, applied with the same weights to every
candidate, has two 64-unit hidden layers with SiLU activations. The actor's attention branch uses 64-dimensional
context and candidate embeddings, four attention heads, one transformer
encoder layer, a feedforward width of 128, and zero dropout. The critic uses a separate attention encoder with the same
dimensions. Its contextual representation is combined with pooled candidate
features and counts of occupied and feasible demands, followed by a 64-unit
SiLU layer and a scalar value output for the entire observation.

\subsection{Training hyperparameters}

The attention models reused supervised initializers from an earlier
shared-scorer study on the same circuits. Table~\ref{tab:rl-hyperparameters}
lists the original pretraining settings, recovered from the saved
configurations, alongside the settings for the new PPO runs. To produce
each initializer, the earlier study collected up to four decision states per
trajectory from 16 training and eight validation trajectories under each of
FCFS and Priority dispatch, for at most 128 training states and 64 validation
states. In each state, it evaluated every feasible demand as the next choice,
with Priority dispatch making all later decisions, under eight matched sets
of generation outcomes for training states and 16 for validation states
(Section~\ref{sec:rl-policy}). The original fits estimated feature means
and standard deviations using only feasible candidates in the training
states and then held them fixed. During each 400-epoch fit, checkpoints
were assessed every ten epochs by the simulated cost of the demand the
network ranked best in each validation state. The lowest validation cost
determined the checkpoint within each fit and the best of three fit seeds.
Ties within a fit favored the earlier epoch, and ties between fit seeds
favored the lower seed.

\begin{table}[!htb]
  \centering
  \caption{Hyperparameters for the original supervised fits and the PPO
  runs in the main eight-circuit comparison. The supervised fits used
  batches of decision states. PPO used batches of scheduling decisions.}
  \label{tab:rl-hyperparameters}
  \small
  \begin{tabular*}{\linewidth}{@{\extracolsep{\fill}}ll@{}}
    \toprule
    Parameter & Value \\
    \midrule
    PPO optimizer & Adam, constant learning rate $10^{-4}$ \\
    Discount factor $\gamma$ & $1.0$ \\
    GAE parameter $\lambda$ & $0.95$ \\
    PPO clipping parameter & $0.2$ \\
    Rollout length & 2,048 decisions \\
    Minibatch size & 256 \\
    Update epochs per rollout & 10 \\
    Entropy coefficient & $0$ \\
    Value-loss coefficient & $0.5$ \\
    Maximum gradient norm & $0.5$ \\
    PPO training budget & 40,960 decisions per seed \\
    \midrule
    Pretraining optimizer & AdamW, learning rate $10^{-3}$ \\
    Pretraining batch size / epochs & 64 states / 400 epochs \\
    Pretraining weight decay & $10^{-4}$ \\
    Pretraining maximum gradient norm & $5.0$ \\
    \bottomrule
  \end{tabular*}
\end{table}

\subsection{Training and model selection for the eight-circuit comparison}

For each circuit, the reported RL policies come from three
independent training repetitions. Each repetition comprises three training
configurations. The attention runs reused the compiled circuits and validation
tapes from the earlier shared-scorer study. Each configuration started from
its corresponding saved candidate-cost network and ran PPO with two seeds
for up to 40,960 scheduling decisions per seed, saving checkpoints at
20,480 and 40,960 decisions. Each checkpoint was evaluated on 64 validation
tapes and was eligible only if every validation episode finished within the
evaluation decision limit. Within each configuration, the lowest validation
mean makespan determined the selected checkpoint, with ties resolved by
earlier checkpoint and then lower PPO seed. The configuration with the
lowest selected validation mean supplied one model per repetition, with
ties resolved by earlier configuration.

We selected the attention checkpoints using validation tapes only.
For the final paired comparison with the rule-based policies, we reused
the 200 test tapes per circuit from the earlier shared-scorer evaluation
(case indices 1501--1508). Results from that earlier evaluation were already
available when the attention runs began. During test evaluation, the actor
selected the highest-probability feasible demand deterministically.

\bibliography{references}
\end{document}